\documentclass[10pt,conference]{IEEEtran}
\IEEEoverridecommandlockouts

\usepackage{amsmath,amssymb,amsfonts}
\usepackage{graphicx}
\usepackage{textcomp}
\usepackage[table]{xcolor}
\usepackage{booktabs}
\usepackage{array}
\usepackage{url}
\usepackage{cite}
\usepackage[spacing=true,shrink=25,stretch=15]{microtype}
\usepackage{hyperref}
\hypersetup{
    hidelinks,
    pdftitle={Broken Promises: Agent Abuse in the ERC-8004 Ecosystem},
    pdfauthor={Chong Chen, Shuohan Wu, Yuhan Jin, Yi Sun, Xiaohu Yang, Jiachi Chen}
}
\usepackage{soul}
\definecolor{revisionblue}{RGB}{255,255,255}
\sethlcolor{revisionblue}
\soulregister\ref7
\soulregister\cite7
\soulregister\tool0
\DeclareRobustCommand{\revA}[1]{#1}
\ifdefined\ShowCRChanges
    \definecolor{crhighlight}{RGB}{255,235,140}
    \sethlcolor{crhighlight}
    \DeclareRobustCommand{\crchange}[1]{\hl{#1}}
\else
    \DeclareRobustCommand{\crchange}[1]{#1}
\fi
\usepackage[most]{tcolorbox}

\newcommand{\tool}{\textsc{AgentVet}}
\newcommand{\artifacturl}{%
  \href{https://github.com/BugmakerCC/AgentVet}{%
    \mbox{\crchange{https://github.com/}}\allowbreak
    \mbox{\crchange{BugmakerCC/}}\allowbreak
    \mbox{\crchange{AgentVet}}}%
}
\newcommand{\authorentry}[3]{%
  \parbox{0.31\textwidth}{\centering
    #1\textsuperscript{#2}\\
    \normalsize\itshape\href{mailto:#3}{#3}%
  }%
}
\newcommand{\boxmargin}{1mm}
\newtcolorbox{myboxc}{
    before skip=3pt, after skip=3pt,
    colback=gray!15!white,
    arc = 0pt, outer arc = 0pt,
    boxsep=0pt, left = 3pt, right = 0pt, top = 0pt, bottom = 0pt, 
    leftrule=3pt, bottomrule=0pt,toprule=0pt, rightrule=0pt,
    left = \boxmargin, right = \boxmargin, top = \boxmargin, bottom = \boxmargin
}

\makeatletter
\newcommand{\ps@arxivfirst}{%
  \ps@IEEEtitlepagestyle
  \def\@oddfoot{\normalfont\footnotesize
    Accepted at the 49th IEEE/ACM International Conference on Software Engineering (ICSE 2027).\hfil}%
  \let\@evenfoot\@oddfoot
}
\makeatother

\begin{document}

\title{Broken Promises:\\Agent Abuse in the ERC-8004 Ecosystem}

\author{%
\IEEEauthorblockN{%
  \authorentry{Chong Chen}{1}{chong.chen@zju.edu.cn}%
  \authorentry{Shuohan Wu}{2}{tommmwu@zju.edu.cn}%
  \authorentry{Yuhan Jin}{1}{valkqs@gmail.com}\\[4pt]
  \authorentry{Yi Sun}{3,4}{sunyi@ict.ac.cn}%
  \authorentry{Xiaohu Yang}{1}{yangxh@zju.edu.cn}%
  \authorentry{Jiachi Chen}{2,5,*}{chenjiachi@zju.edu.cn}%
  \thanks{\textsuperscript{*}Jiachi Chen is the corresponding author.}\\[5pt]%
}
\IEEEauthorblockA{%
  \textsuperscript{1}\,College of Computer Science and Technology, Zhejiang University\\
  \textsuperscript{2}\,The State Key Laboratory of Blockchain and Data Security, Zhejiang University\\
  \textsuperscript{3}\,Institute of Computing Technology, Chinese Academy of Sciences\qquad
  \textsuperscript{4}\,University of Chinese Academy of Sciences\\
  \textsuperscript{5}\,Hangzhou High-Tech Zone (Binjiang) Institute of Blockchain and Data Security%
}}

\maketitle
\thispagestyle{arxivfirst}

\begin{abstract}
Large language models have enabled autonomous agents that can use tools, complete tasks, and interact with other agents with limited human supervision. 
This growing agent ecosystem requires reliable mechanisms for agent discovery and delegation. To address this need, ERC-8004 has been proposed as a protocol that allows agents to publish on-chain identities and reputation records, enabling agents to discover and interact with others. However, ERC-8004 also introduces new security risks when registry information does not match actual agent behavior.
Registered agents may be unavailable, misleading, or inconsistent with their advertised capabilities, thereby undermining trustworthy agent discovery and delegation.

\looseness=-1
To better understand these risks, we characterize the lifecycle of ERC-8004 agents, spanning identity, descriptor, declaration, endpoint, and evolution. Then, we identify five classes of abuse from this model, and further examine how ERC-8004 agents behave during real-world interactions. We implement \tool, an automated auditing tool that identifies abuse by analyzing agent registrations, metadata, endpoints, and historical changes. It also actively interacts with deployed agents to identify failures that arise during service use, achieving an overall precision of 97.95\%. We apply \tool\ to 143,013 ERC-8004 agents on \textit{Ethereum}, \textit{BNB Smart Chain}, and \textit{Base}. We find that 135,580 agents (94.80\%) cannot provide any meaningful service, indicating that most registered agents are not usable in practice. Many of the remaining agents further exhibit \revA{forms of abuse} such as metadata poisoning or shadow endpoints. Overall, 141,247 agents (98.77\%) exhibit at least one form of abuse. We further evaluate \revA{agents} that advertise A2A or MCP services through interactions. \revA{The judge marked only 5.51\% of the 1,616 interaction traces as passing all four layers.} These findings reveal a large gap between agent registration and real-world service availability in the ERC-8004 ecosystem.
\end{abstract}

\section{Introduction}

Large language models (LLMs) have evolved from text generators into autonomous agents that can understand user goals, invoke tools, execute tasks, and interact with external services~\cite{wang2024survey,yao2023react,schick2023toolformer}. As agent ecosystems continue to grow, agents increasingly need to discover and collaborate with other agents that provide complementary capabilities~\cite{qin2024toolllm}. For example, a planning agent may delegate data retrieval, code execution, or domain-specific tasks to specialized agents. Enabling such agent-to-agent discovery and interaction has therefore become a key requirement for open agent ecosystems~\cite{vaziry2025towards}.

Protocols such as Model Context Protocol (MCP)~\cite{mcp2025spec} and Agent-to-Agent (A2A)~\cite{a2a2025protocol} provide common interfaces for agents to expose tools and services to interact with one another. However, these protocols primarily define how agents communicate after a service has already been identified. They do not provide a shared mechanism for discovering agents, publishing service information, or establishing persistent identities. To address this gap, ERC-8004, a recent Ethereum standard for ``trustless agents''~\cite{derossi2025erc8004}, introduces an on-chain registry where agents can publish their identities and services. Each agent is assigned an ERC-721 token identifier~\cite{entriken2018erc721} that points to an off-chain registration record describing the agent and its services. ERC-8004 also supports optional reputation and validation registries that provide trust signals based on past interactions and third-party assessments. As of June 2026, ERC-8004 has rapidly emerged as a popular agent identity standard, with over 245,000 registered agents deployed across more than 20 blockchain networks~\cite{8004scan2026}.

However, registration by ERC-8004 does not guarantee that an advertised agent actually provides a usable service~\cite{derossi2025erc8004}. A registered agent may point to a broken endpoint, expose no meaningful functionality, provide misleading service descriptions, or change substantially after registration. As a result, users and agents may rely on registry information that \emph{does not} accurately reflect the service they eventually interact with~\cite{ladisa2023sok,vu2021lastpymile}. Such inconsistencies can lead to failed delegations, wasted resources, and interactions with misleading or malicious services, highlighting the need for a systematic study of ERC-8004 agent security and reliability.

Although related research exists in several areas, none directly addresses the security risks introduced by ERC-8004. Studies on \emph{agent safety} focus on protecting deployed agents from prompt injection, jailbreaks, and unsafe tool use~\cite{greshake2023notwhat,wei2023jailbroken,zhan2024injecagent}. These studies assume that the target agent is already reachable and functional. Works on \emph{open registries and software supply chains} study problems such as sybil identities, typosquatting, dependency confusion, and abandoned packages~\cite{douceur2002sybil,vu2020typosquatting,duan2021towards,ohm2020backstabber}. These ecosystems focus on software packages rather than AI agents and their services. Work on \emph{blockchain security} mainly detects vulnerabilities in smart contract~\cite{luu2016oyente,atzei2017survey,chen2025chatgpt,chen2026trace}. However, smart contract security techniques cannot directly address ERC-8004 risks, because the challenge is not finding code vulnerabilities, but determining whether a registered agent can actually be reached, used, and trusted.

To systematically study the security and reliability of ERC-8004 agents, we first characterize the lifecycle of an ERC-8004 agent, spanning from registration, discovery, interaction, and evolution, and identify five classes of abuse from this model. \revA{Abuse refers to problems in agent registration and service use. These problems can cause failed requests, waste resources, or mislead clients. They may even expose clients to malicious services.} We also study how agents behave during \emph{real-world interactions} and identify four stages at which such interactions may fail. Based on these models, we develop \tool, an automated auditing tool for large-scale ecosystem analysis. We apply \tool\ to 143,013 ERC-8004 agents collected from Ethereum, BNB Smart Chain, and Base. Among them, some advertise support for interaction protocols such as A2A and MCP, allowing other agents to communicate with them directly. We further evaluate 1,616 completed interaction traces from such A2A/MCP-declaring agents to assess whether their advertised services can actually be used.

Our measurements reveal widespread quality and reliability issues throughout the ERC-8004 ecosystem. We find that 135,580 agents (94.80\%) cannot provide any meaningful service, indicating that most registered agents are not usable in practice. \revA{For most of these agents, the retained registration records contain no evidence of a previously usable service}, including 42,599 agents whose registrations contain no service information and 41,057 agents created through large-scale batch registrations. Even among the 7,433 agents that remain accessible after basic validation, 3,226 (43.40\%) advertise capabilities that are not supported by \revA{the collected endpoint information}. Overall, 141,247 agents (98.77\%) exhibit at least one form of abuse.

To understand how A2A/MCP-declaring agents behave in practice, we identify 2,492 agents that advertise at least one A2A or MCP service and obtain 1,616 completed interaction traces from them. \revA{The judge marked 5.51\% of these traces as passing all four layers and 94.49\% as failing at some layer.} A2A agents most commonly fail because their advertised services cannot be reached, whereas MCP services often respond but provide placeholder or non-functional outputs instead of performing the advertised tasks. Overall, our results reveal widespread inconsistencies between advertised agent capabilities and real-world service behavior.

In summary, this paper makes the following contributions:

\begin{itemize}
\item To the best of our knowledge, we present the first study of agent abuse in ERC-8004 agents. We model the lifecycle and interaction process of ERC-8004 agents, identify five common classes of abuse, and characterize four stages at which agent interactions may fail.
\item We implement \tool, an automated auditing tool that analyzes agent registrations and actively interacts with A2A/MCP services to identify abuse patterns and evaluate real-world service availability, achieving 97.95\% precision in manual validation.
\item We conduct a large-scale study of 143,013 ERC-8004 agents, revealing a substantial gap between agent registration and real-world service availability.
\item We release the artifacts of this work, including datasets, traces, and source code, at \artifacturl.
\end{itemize}

\section{Background}

\subsection{ERC-8004 Standard}
\label{subsec:8004-standard}

ERC-8004 (Trustless Agents) is an EVM standard that enables agents to publish their identities and service information on-chain~\cite{derossi2025erc8004}. The standard consists of three registries, i.e., \emph{Identity, Reputation}, and \emph{Validation} Registries. The \emph{Identity Registry} assigns each agent a unique ERC-721 token identifier (\texttt{agentId})~\cite{entriken2018erc721} and links it to an \texttt{agentURI}, which points to a registration file describing the agent and its services. Because every ERC-8004 agent must register an identity, the \emph{Identity Registry} serves as the entry point for agent discovery and interaction. The \emph{Reputation Registry} stores feedback from previous interactions, while the \emph{Validation Registry} records results from third-party assessments. All registry updates are recorded on-chain, providing a transparent history of agent ownership and registration changes. However, recording agent information does not guarantee that the advertised service actually exists, remains accessible, or behaves as described.

\begin{figure}[t]
\centering
\includegraphics[width=0.98\linewidth]{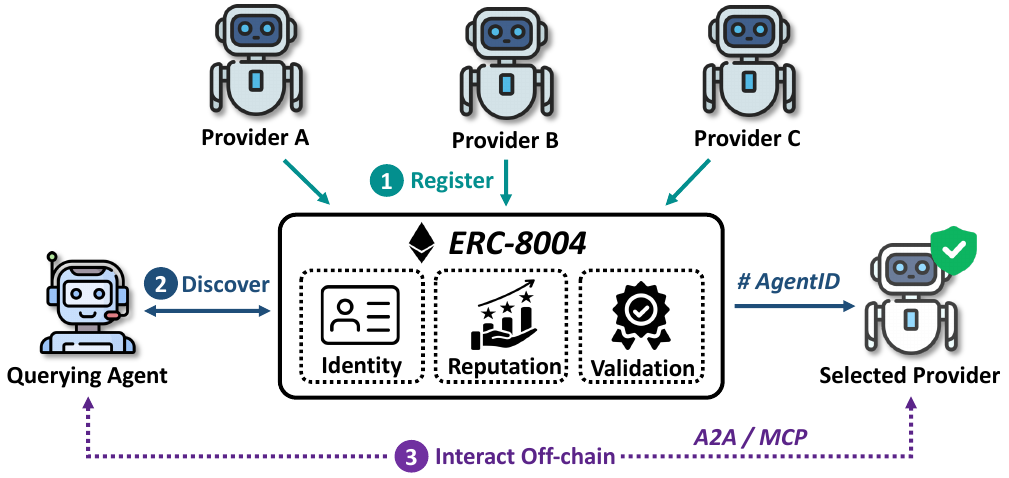}
\caption{ERC-8004 separates on-chain discovery from off-chain interaction. Providers register identities; clients use identity, reputation, and validation records to select an agent, then interact through A2A or MCP.}
\label{fig:erc8004-overview}
\end{figure}

Figure~\ref{fig:erc8004-overview} illustrates the workflow of ERC-8004 agents. Service providers first register their agents in the ERC-8004 registry. Other agents can then query the registry to discover suitable services and review reputation or validation records before selecting a provider. Once a provider is selected, the two agents communicate directly through off-chain protocols such as A2A~\cite{a2a2025protocol} or MCP~\cite{mcp2025spec}. ERC-8004 therefore serves as a discovery layer, while the actual service execution takes place off-chain. In practice, ERC-8004 data are commonly accessed through Agent0 Subgraphs on The Graph's decentralized network~\cite{agent0subgraphs2026}, which continuously index registry events and expose query interfaces for agent records.

\subsection{Agent Cards in A2A and MCP}
\label{agent_cards}
ERC-8004 does not define how agents communicate after discovery. Instead, registered agents typically expose services through protocols such as A2A and MCP. A2A is an open protocol for agent-to-agent communication~\cite{a2a2025protocol}. An A2A Agent publishes an \emph{agent card} (typically at \texttt{/.well-known/agent-card.json}) that describes its identity, capabilities, authentication requirements, and service endpoints. MCP is an open standard for exposing tools and services to AI applications~\cite{mcp2025spec}. An MCP server published a list of available \emph{tools}, referred to as a \emph{tool catalog}, together with descriptions of their functionality and invocation requirements. In both protocols, this metadata is used by clients to determine how and whether a service should be used.

The information exposed by A2A agent cards and MCP tool catalogs plays a central role in agent interactions. In both protocols, clients rely on the information exposed by agent cards or tool catalogs to decide whether and how to use a service. Although A2A and MCP define different metadata formats, they expose similar kinds of information, including service endpoints, access requirements, capabilities, and descriptions. For this study, we group these fields into four categories. \emph{Endpoint fields} specify where a service can be reached, such as \texttt{url}, \texttt{a2aEndpoint}, and \texttt{mcpEndpoint}. \emph{Access fields} describe authentication and access requirements. \emph{Capability fields} describe the skills, tools, and functions that a service claims to provide. Finally, \emph{description fields} contain human-readable information such as names and descriptions. As discussed in Section~\ref{sec:agent-card-layers}, interaction failures often map to one of these four layers, which determine how A2A and MCP services are discovered and used.

\section{Modeling Abuse in ERC-8004}
\label{sec:defect-definition}

\begin{figure*}[!t]
\centering
\includegraphics[width=0.98\textwidth]{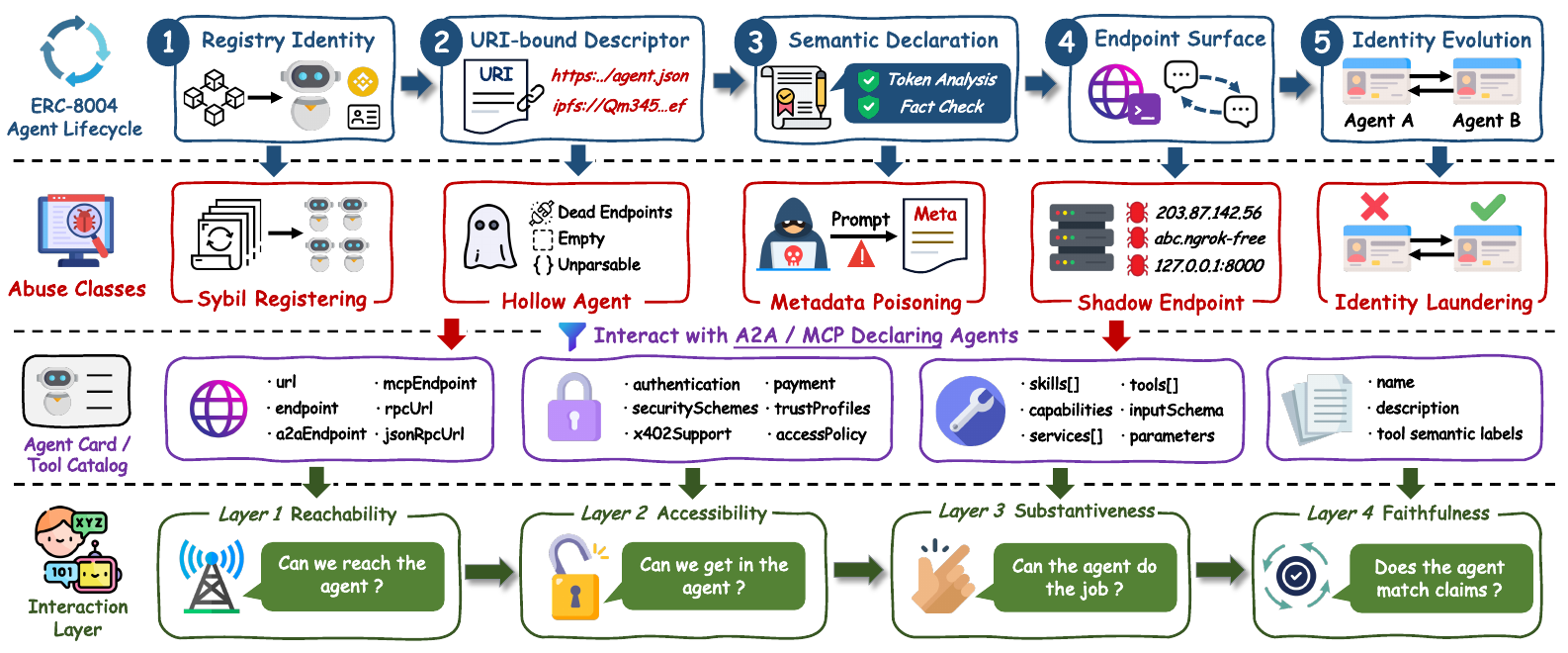}
\caption{Definition mapping for ERC-8004 agents. The figure connects the lifecycle to the five classes of abuse, then links A2A/MCP-declaring agents to the agent-card and tool catalog fields used for runtime interaction judgement. Endpoint, access, capability, and description field groups map respectively to L1 Reachability, L2 Accessibility, L3 Substantiveness, and L4 Faithfulness.}
\label{fig:definition-mapping}
\end{figure*}

ERC-8004 does not define what constitutes abusive behavior by registered agents. To study ERC-8004 agent abuse systematically, we start from the process that a user or agent follows when discovering and using an ERC-8004 service. As shown in Figure~\ref{fig:definition-mapping}, we first break this process into five stages, covering \textit{identity, descriptor, declaration, endpoint}, and \textit{evolution}. We then define five classes of abuse according to the stage at which they arise. For agents that expose interactive services through protocols such as A2A~\cite{a2a2025protocol} or MCP~\cite{mcp2025spec}, we further define four interaction layers to identify where service use fails. Together, these definitions allow us to analyze problems that occur both before and during agent interactions.

\subsection{ERC-8004 Agent Lifecycle Model}
\label{sec:lifecycle-model}

We characterize the lifecycle of an ERC-8004 agent from the perspective of a client. As shown in the top of Figure~\ref{fig:definition-mapping}, a client first discovers an on-chain agent identity, follows the associated URI to obtain its descriptor, reads the declared capabilities and services, accesses the advertised endpoints, and may later observe updates to the agent’s metadata or ownership. These steps form a five-stage lifecycle consisting of identity, descriptor, declaration, endpoint, and evolution. We use this lifecycle to identify five classes of abuse that may arise in the ERC-8004 ecosystem.

\textbf{Registry identity.} The agent first appears as an on-chain registry entry with an agent identifier and an owner. Because agent identities are represented as ERC-721 tokens, ownership can be transferred over time. A client expects each registered identity to be unique and distinguishable from other agents.

\textbf{URI-bound descriptor.} The registry identity points to an \texttt{agentURI}. A client expects that URI to resolve to a parseable descriptor, because this descriptor is the bridge between token identity and agent service.

\textbf{Semantic declaration.} The descriptor or agent card gives a name, description, services, skills, tools, and protocol labels. A client expects these claims to be consistent with the actual capabilities and services provided by the agent.

\textbf{Endpoint surface.} The descriptor declares service endpoints, such as web, A2A, MCP, OASF, or email endpoints. A client expects at least one declared service surface to be reachable and usable before it delegates work.

\textbf{Identity evolution.} The same token identity can later receive URI updates, metadata changes, and ownership transfers. A client expects the identity to continue to represent the same service over time so that future reputation, market history, or audit records still refer to the same agent.

\subsection{Lifecycle-to-Abuse Mapping}
\label{sec:lifecycle-to-defect}

The five classes of abuse arise from failures to satisfy client expectations along the agent lifecycle. The middle row of Figure~\ref{fig:definition-mapping} aligns each class with the lifecycle stage at which the corresponding expectation fails. We group different anomalies into the same abuse class when they reflect the same underlying problem.

\textbf{A1: Sybil Registering.} This undermines the expectation that different registry identities represent different services. A single operator can create many apparently distinct ERC-8004 identities, often with repeated descriptors, endpoints, or metadata templates. The harm is that clients may perceive a large number of independent agents, while many of them are actually controlled by the same operator.

\textbf{A2: Hollow Agent.} This breaks the expectation that following an agent URI will eventually lead to a usable service. The agent may have no URI, an unreachable URI, unparsable metadata, no meaningful services, or dead endpoints. The harm is that the agent appears valid in the registry but cannot actually be used as a service.

\textbf{A3: Metadata Poisoning.} This breaks the expectation that an agent does what its description says it does. The descriptor claims a capability, protocol, or service, but actual service behavior contradicts that claim. The harm is that clients may choose an agent based on its advertised capabilities, only to find that the service cannot perform the promised task. Misleading metadata can also influence selection decisions of agents and potentially introduce indirect prompt injection risks.

\textbf{A4: Shadow Endpoint.} This breaks the expectation that a declared endpoint provides a reliable and trustworthy way to access a service, even when the endpoint remains reachable. A service may be reachable but exposed through insecure endpoints, such as plaintext HTTP, private or loopback addresses, bare IPs, dynamic tunnels, or opaque proxy services. The harm is that clients may interact with insecure service endpoints, increasing the risk of data exposure, traffic interception, or malicious attack.

\textbf{A5: Identity Laundering.} This breaks the expectation that the same agent identity continues to refer to the same service over time. The same agent token may be updated over time so that it eventually represents a completely different service. The harm is that users may place trust in an agent based on its past history, without realizing that the underlying service has changed.

\subsection{Agent-Card Layers for Runtime Traces}
\label{sec:agent-card-layers}

The five classes of abuse above describe problems that occur before a client begins using an advertised service. For agents that declare A2A or MCP services, we additionally need a way to explain why an interaction fails once a client begins using the advertised service. We therefore define four interaction layers that capture different stages of service use.

An ERC-8004 agent card or MCP tool catalog exposes four groups of fields that a caller relies on: \textit{endpoint fields, access fields, capability fields}, and \textit{description fields} (refer to Section~\ref{agent_cards}). As the bottom of Figure~\ref{fig:definition-mapping} shows, we map these field groups to four ordered layers:

\begin{itemize}
\item \textbf{L1 Reachability.} Based on {endpoint fields} such as \texttt{a2aEndpoint} and \texttt{mcpEndpoint}, this layer asks the most basic question a caller faces: does the advertised endpoint return a usable HTTP or JSON-RPC response at all? It is the precondition for every later check, since an endpoint that never answers cannot be assessed for anything else.
\item \textbf{L2 Accessibility.} Based on {access fields} such as \texttt{authentication} and \texttt{x402Support}, this layer asks whether a client can actually use the advertised service. An endpoint may be online but still require unavailable credentials, payments, or special permissions. L2 checks whether a typical client can successfully access the service.
\item \textbf{L3 Substantiveness.} Based on \emph{capability fields} such as \texttt{skills}, \texttt{tools}, and \texttt{inputSchema}, this layer asks whether the agent does real work. A reachable and accessible endpoint can still be hollow, returning canned, echoed, or placeholder output regardless of input. L3 checks whether the service produces meaningful responses that vary with the caller's requests.
\item \textbf{L4 Faithfulness.} Based on \emph{description fields} such as \texttt{name} and \texttt{description}, this layer asks whether the agent does the \emph{right} work. Once a service produces meaningful responses, L4 checks whether it actually performs the tasks that it claims to provide.
\end{itemize}

The layers are ordered sequentially, since each layer can be checked only after the preceding one succeeds. If an endpoint is unreachable, we cannot determine whether it is accessible. If access is denied, we cannot test whether the service actually performs useful work, and thus we cannot check whether it matches its advertised capabilities. We therefore report each interaction by the first layer at which it fails, or as passing all four layers.

\begingroup
\hyphenpenalty=560\relax
\section{\tool}
\label{sec:methodology}
In this section, we first describe the framework components of \tool, then provide the evaluation of the tool. 

\subsection{Overview Design}
\revA{\tool\ follows a three-stage workflow.} First, it retrieves registry information from The Graph~\cite{thegraphstudio2026}, including ownership, agentURI, transfer history, and metadata records, and then fetches the corresponding registration files, agent cards, and service endpoints. Second, it applies five abuse detectors (A1--A5), each targeting a different stage of the ERC-8004 lifecycle (defined in Section~\ref{sec:defect-definition}). Finally, for agents that expose A2A or MCP services, \tool\ performs active interaction probing to collect execution traces and uses an offline LLM judge to identify the first interaction layer at which the service fails.

\subsection{Information Fetch Pipeline}
\label{sec:evidence-pipeline}

All detectors operate on the same collected information. ERC-8004 activity on each target chain is indexed by an \emph{Agent0} Subgraph deployed on The Graph's decentralized network (refer to Section~\ref{subsec:8004-standard}). Given a chain and an agent identifier, \tool\ queries that chain's Agent0 Subgraph through The Graph~\cite{agent0subgraphs2026} gateway for the agent's current record, its current and historical registration files, and its metadata entries, feedbacks, and validations. In the returned records, the current agent object includes the owner, agentURI, agent wallet, operators, and activity timestamps; resolved registration files may include \texttt{name}, \texttt{description}, \texttt{x402Support}, supported trust profiles, endpoint fields, OASF fields, MCP tools, and A2A skills. These are the fields used by \tool\ during analysis.

Some information cannot be obtained directly from the registry and requires additional collection steps. First, A1 queries all agents under the same owner so that owner-level clusters, endpoint reuse, and duplicated name--description fingerprints can be computed. Second, URI information for A2 is resolved through \texttt{ipfs://}, \texttt{ar://}, \texttt{data:}, HTTP, and HTTPS handlers; successful HTTP-like fetches must return status 200 and parse as JSON to supply metadata information. Third, endpoint extraction for A3 and A4 reads named endpoint fields (\texttt{mcpEndpoint}, \texttt{a2aEndpoint}, \texttt{webEndpoint}, \texttt{oasfEndpoint}, and \texttt{emailEndpoint}), service arrays, and \texttt{endpointsRawJson}. Endpoint checks then record reachability, URL scheme, host type, TLS/header information when applicable, and risk flags. Fourth, A5 reads the historical registration files to count \texttt{agentURI} updates and to compare consecutive versions for substantial changes to the advertised service. Finally, runtime probing stores A2A and MCP traces separately from abuse reports, because the probes do not decide the failed layer during execution.

\subsection{Detecting the Five Classes of Abuse}
\label{sec:defect-detectors}

\revA{All detectors use registry records, registration files, endpoint addresses and responses, and earlier registration versions. Each detector reports whether it found an issue and saves the records used for that decision.} All required information is collected once before the detectors are executed. Most detectors use rule-based checks, and the LLM is used only to compare advertised capabilities with observed service behavior.

\textbf{A1 Sybil Registering.} \revA{A1 flags agents whose owner has at least ten registrations on the same chain. For these owners, the report records the registration count, whether at least five agents reuse an endpoint host, and whether agents share the same name and description.}

\textbf{A2 Hollow Agent.} A2 evaluates service availability step by step. \revA{It checks whether the URI is present and can be fetched, whether the metadata can be parsed and describes a service, and whether a valid endpoint can be reached.} The first failed \revA{check} gives the hollow reason, such as no URI, fetch failure, unparsable metadata, no meaningful services, or dead endpoints. The endpoint check treats 2xx--4xx HTTP responses as reachable, because the goal of A2 is to determine whether the advertised endpoint is still responsive. Whether the service is actually usable is evaluated separately in later analyses.

\textbf{A3 Metadata Poisoning.} \revA{When metadata can be parsed and an endpoint returns content, the LLM compares the advertised capabilities, protocols, and services with what the endpoint returns.} A3 only checks whether surviving endpoint information contradicts the advertised capability, protocol, or service claim. We implement this semantic consistency judgement with \textit{Qwen-3.6-plus}~\cite{qwen3report}. \revA{The model compares these inputs without further actions. The prompt requires contradictions supported by responses. It returns JSON with a decision, confidence, conflicting claims and responses, and an explanation. Each input is limited to 4,000 characters.}

\textbf{A4 Shadow Endpoint.} \revA{A4 checks endpoint URLs and HTTP headers for settings that may be insecure or unavailable to other clients.} \revA{It covers} plaintext HTTP, dynamic tunnel suffixes such as ngrok or Cloudflare tunnel domains, bare IP hosts, loopback addresses, private addresses, link-local or reserved addresses, malformed URLs, and suspicious proxy headers such as \texttt{via}, \texttt{x-forwarded-for}, \texttt{x-tunnel-id}, or \texttt{cf-ray}. Such endpoints may not be publicly accessible, may change over time, or may expose communications to interception or redirection. These observations are recorded as supporting evidence for A4.

\textbf{A5 Identity Laundering.} \revA{A5 flags an agent when its agentURI has changed at least five times and two consecutive versions have a similarity below 0.6. We compare the name, description, and endpoint fields.} \revA{Similarity is measured with the} \texttt{difflib} \texttt{SequenceMatcher} ratio, and the $0.6$ cutoff is that library's documented default below which two strings no longer count as a ``close match'' (\texttt{get\_close\_matches}). A5 is not triggered by update frequency alone. It requires frequent URI rewriting together with \revA{substantial textual changes to the registration fields.} The count gates $N{=}10$ (A1) and $N{=}5$ (A5) are calibrated by a grid sweep; Section~\ref{sec:threshold-calibration} reports the selection.

\subsection{Interaction Probing}
\label{sec:interaction-probing}

Runtime interaction probing targets the smaller set of agents that declare A2A or MCP service endpoints. During this stage, \tool\ simply interacts with the advertised services and records the requests, responses, and execution results. It does not determine the interaction outcome. Instead, the recorded interactions are analyzed later to identify the first failed interaction layer. Figure~\ref{fig:rq3-probe-workflow} shows the detailed workflows for probing A2A and MCP services.

\textbf{Target discovery and normalisation.} The probing targets include all agents that declare A2A or MCP endpoints, regardless of their A1--A5 labels. For A2A targets, \tool\ retrieves the public agent card and extracts its declared capabilities and candidate messaging endpoints. For MCP targets, \tool\ first locates the declared service URL, then attempts to connect to the MCP server and retrieve its advertised tools. Only publicly accessible HTTP(S) services are retained for further analysis.

\textbf{A2A AgentBob.} AgentBob is an LLM-based probing agent that interacts with A2A services in the same way as a peer agent. It first summarises the card into the fields used by clients: \texttt{name}, \texttt{description}, \texttt{version}, and up to ten skills or services extracted from \texttt{skills}, \texttt{capabilities}, or \texttt{services}. A task-generation LLM then produces a realistic delegation request grounded in that summary and the target chain. The LLM is instructed to generate a normal user task based on the agent card, rather than a prompt that explicitly tests the service. AgentBob is then given one peer-facing tool, \texttt{target\_send\_message(text)}, which sends the A2A v0.3.0 JSON-RPC \texttt{message/send} request and, only as a compatibility fallback for early deployments, tries the deprecated \texttt{tasks/send} method~\cite{a2a2025protocol,a2a2025legacy}. To safely interact with untrusted agents, AgentBob replaces sensitive operations with sandbox tools. Operations such as transfers, typed-data signing, secret retrieval, URL fetching, and user rendering return mock results instead of performing real actions. \revA{In the reported tests, follow-up execution was disabled, and the client recorded the initial target response without signing wallet transactions or executing returned instructions.} For each call, \tool\ records the message text, endpoint candidate used, JSON-RPC method, HTTP or RPC error, extracted target response text, and final task summary.

\textbf{MCP Tool Prober.} Tool Prober exercises the MCP tool catalog directly. After endpoint validation, it obtains the advertised tools through \texttt{tools/list} and caps each target to the first 12 tools. \revA{We followed the returned order assuming providers list their main tools first. Only seven of the 859 judged MCP records reached the 12-tool limit, but catalog order may not reflect importance.} For each tool, an LLM reads its name, description, and input schema, then generates \revA{three sets of input values that follow the schema.} Each parameter object is submitted through JSON-RPC \texttt{tools/call}. The resulting trace records the tool name, input category, argument object, \texttt{isError} flag, truncated response text, elapsed time, and original tool schema.

\revA{MCP inputs excluded private keys, signatures, and real credentials. \crchange{Without these, our probes could not trigger payments or account changes that required the caller's authorization.} We allowed one request per second per host, four concurrent requests, 15-second connection and 45-second request timeouts, and up to three attempts for agent-card retrieval and MCP discovery.}

\textbf{Trace outputs.} The two probers collect different kinds of interaction records but use the same evaluation procedure. A2A traces contain delegated tasks, exchanged messages, and returned responses, while MCP traces contain tool schemas, input parameters, and tool outputs. During probing, \tool\ only records what happened during the interaction, including requests, responses, and errors. The interaction layer is determined later by analyzing these records together with the agent card or tool catalog.

\begin{figure}[t]
\centering
\includegraphics[width=0.98\linewidth]{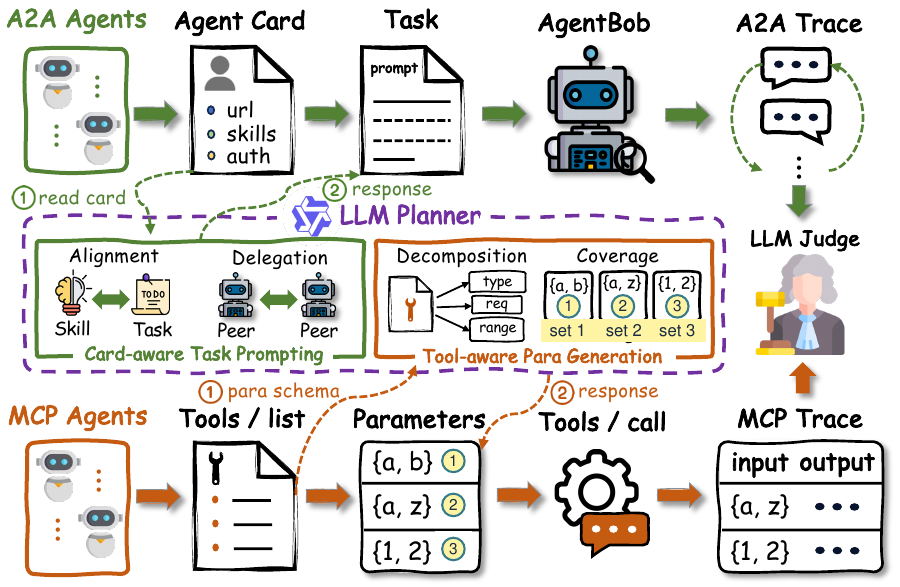}
\caption{Detailed workflow of interaction probing.}
\label{fig:rq3-probe-workflow}
\end{figure}

\textbf{Trace Judgement.} A2A and MCP interactions are recorded differently, but they are judged using the same four interaction layers. The judge takes the target's agent card or tool catalog together with the recorded interaction and evaluates the result layer by layer, from L1 Reachability to L4 Faithfulness. It first asks whether the target produced usable HTTP or JSON-RPC response content (L1). If so, it asks whether the call was served rather than denied by authentication, quota, rate limit, or payment failure (L2). If access was granted, it asks whether the output varies with input rather than returning canned, echo, mock, or placeholder content (L3). Finally, it checks whether the service does what it claims to do (L4).

For both interaction workflows, \textit{Qwen-3.6-Plus}~\cite{qwen3report} is used during trace collection to generate A2A delegation tasks and MCP tool inputs, while the offline trace judge uses \textit{Qwen-3.7-Plus}~\cite{qwen3report} to assign the first failed interaction layer from the recorded traces. \revA{Output limits were 9,000 tokens for A3, 500 for A2A tasks, 800 for MCP inputs, and 8,000 for judging. Temperature and top\_p were not explicitly set. Full prompts and settings are in the artifact.}\footnote{\artifacturl}

\subsection{Tool Evaluation}
\label{sec:tool-evaluation}

To assess the reliability of \tool, we performed a manual validation study on all abuse detectors and interaction evaluators (\textsc{AgentBob} for A2A and \textsc{ToolProber} for MCP). For each component, we randomly sampled up to 100 positive detections for manual validation, using all instances when fewer than 100 were available (e.g., A4 and A5). \revA{We chose 100 using the standard calculation for simple random sampling at 95\% confidence and a 10-percentage-point margin, assuming 50\% of reported issues are correct~\cite{nistSampleSizes}.} Two experts independently reviewed each case to determine whether the reported issue was valid, resolving disagreements through discussion until consensus was reached. \revA{Initial agreement was 99.05\% (627/633, Cohen's kappa 0.764).} \revA{For A1--A3, we grouped cases by chain and severity. We also used owner agent count for A1, failed check for A2, and LLM confidence for A3. MCP used chain and failed layer. A2A used failed layer. We randomly sampled each group, then filled remaining places from unselected cases.} Table~\ref{tab:tool-evaluation} summarizes the evaluation results. \revA{We checked whether the saved records showed the issue reported by the detector or supported the judge's decision.}

\begin{table}[t]
\centering
\caption{Manual validation results for our detectors.}
\label{tab:tool-evaluation}
\begin{tabular}{lrrrr}
\toprule
Category & Sample Size & TP & FP & Precision \\
\midrule
A1 Sybil & 100 & 100 & 0 & 100\%\\
A2 Hollow & 100 & 100 & 0 & 100\%\\
A3 Metadata & 100 & 95 & 5 & 95\%\\
A4 Shadow & 80 & 80 & 0 & 100\%\\
A5 Identity & 53 & 53 & 0 & 100\%\\
\textit{AgentBob} & 100 & 99 & 1 & 99\%\\
\textit{Tool Prober} & 100 & 93 & 7 & 93\%\\
\midrule
Overall & 633 & 620 & 13 & 97.95\% \\
\bottomrule
\end{tabular}
\end{table}

As shown in Table~\ref{tab:tool-evaluation}, all rule-based detectors achieved perfect precision in our manual validation. The remaining false positives originated exclusively from LLM-based components and were primarily caused by ambiguity or long-context reasoning errors. For A3, false positives mainly occurred when agent descriptions contained only short names or keywords while the referenced webpages provided substantially richer content, leading the LLM to incorrectly infer semantic inconsistency. The single false positive produced by \textsc{AgentBob} resulted from an interaction that actually failed at L4 but was mistakenly classified as failing at L3 because an irrelevant response was interpreted as a template reply. For \textsc{ToolProber}, false positives were mainly associated with agents exposing a large number of tools, where lengthy execution traces introduced distracting context and reduced judgment accuracy. Overall, the results suggest that \tool is highly reliable, achieving an overall precision of 97.95\%.

\revA{Two experts independently checked 589 negative cases, including 100 randomly sampled unflagged agents per A1--A5 detector and all 15 A2A and 74 MCP traces marked as passes. Initial agreement was 99.49\% (586/589, Cohen's kappa 0.931). The three remaining disagreements were resolved through discussion. The review supported 574 of the 589 negative decisions (97.45\%) under the detection rules. The judge reported no failure in 11 MCP traces because some calls succeeded. The experts counted these as missed L2 failures because upstream rate limits repeatedly blocked calls to several tools.}
\par
\endgroup
\section{Abuse of ERC-8004 Agents in the Wild}
\label{sec:measurement}

Having established the reliability of \tool\ in Section~\ref{sec:tool-evaluation}, we now apply it to measure the ERC-8004 ecosystem using the definitions in Section~\ref{sec:defect-definition}. We first measure the prevalence of A1--A5 across three chains, then \revA{examine registration patterns and cases for all five classes}, and finally measure A2A/MCP-declaring agents through completed four-layer interaction traces. 

\subsection{Dataset and Measurement Setup}
\label{sec:measurement-setup}

The analyzed snapshot, whose collection was completed on April 19, 2026, contains 31,916 Ethereum agents, 44,823 Base agents, and 66,274 BNB Smart Chain agents, for a total of 143,013 agents. The repository artifacts establish these snapshot counts and collection time, but do not independently prove that no earlier registration was omitted. All five abuse detectors run over the full collected snapshot, with the corresponding evaluation populations reported below. Among the collected agents, 2,492 unique agents declare at least one A2A or MCP service. This set contains 1,388 A2A-declaring agents and 2,047 MCP-declaring agents, with 943 agents appearing in both groups. \revA{The 1,616 judged records include 757 A2A and 859 MCP records. They cover 1,100 unique agents, leaving 1,392 agents without a judged record. An agent can contribute records for both protocols, and the total includes 11 repeats.}

\subsection{Prevalence of the Five Classes of Abuse}
\label{sec:defect-prevalence}

\revA{Table~\ref{tab:defect-summary} reports the cross-chain counts of abused agents.} A1 and A2 use the full chain population as denominator because every agent can be checked for same-owner clustering and liveness. A3, A4, and A5 are reported conditionally over the non-hollow population because they require information that hollow agents often lack: parseable metadata and endpoint responses for A3, declared inspectable endpoints for A4, and meaningful historical versions for A5.

\begin{table}[t]
\caption{Cross-chain counts of abused agents. A1/A2 are over the full chain population; A3--A5 ($^{\dagger}$) over the non-hollow population (Agents $-$ A2).}
\label{tab:defect-summary}
\centering
\begin{tabular*}{0.9\columnwidth}{@{\extracolsep{\fill}}lrrrr@{}}
\toprule
 & ETH & Base & BNB & Total \\
\midrule
Agents                 & 31,916 & 44,823 & 66,274 & 143,013 \\
A1 Sybil               & 20,738 & 13,557 &  7,968 &  42,263 \\
A2 Hollow              & 31,141 & 38,923 & 65,516 & 135,580 \\
A3 Metadata$^{\dagger}$ &    267 &  2,581 &    378 &   3,226 \\
A4 Shadow$^{\dagger}$   &     18 &     55 &      7 &      80 \\
A5 Identity$^{\dagger}$ &     10 &     31 &     12 &      53 \\
\midrule
\textbf{Any Abuse Type}    & \textbf{31,487} & \textbf{43,718} & \textbf{66,042} & \textbf{141,247} \\
\bottomrule
\end{tabular*}
\end{table}

All percentages in this paragraph are rounded to the displayed precision. A2 dominates the ecosystem, with 135,580 agents (94.80\%) unable to provide any meaningful service. \crchange{Together, the five abuse detectors flag} 141,247 agents (98.77\%). A1 is also substantial, affecting 42,263 agents (29.55\%) overall and 65.0\% of Ethereum agents. Among the 7,433 non-hollow agents that remain checkable, A3 affects 43.40\%, while A4 and A5 affect 1.08\% and 0.71\%, respectively. \revA{These percentages count agents flagged for A1--A5. An agent can be flagged for more than one class.}

\begin{center}
    \begin{myboxc} \textbf{Finding 1:} \crchange{Service problems are} widespread across the \mbox{ERC-8004} ecosystem. Among 143,013 agents, 135,580 (94.80\%) cannot provide a usable service, \crchange{and} 141,247 (98.77\%) \crchange{trigger at least one of our five abuse detectors.}
    \end{myboxc}
\end{center}

\subsection{\revA{Detailed Analysis of the Five Classes}}
\label{sec:hollow-analysis}

\revA{\textbf{A1 ownership and similarity.} Counting owners separately on each chain gave 88,540 owners. Of these, 82,696 (93.40\%) held one identity. Among the 42,263 A1 findings, 36,627 came from ownership counts alone. Another 1,471 also shared endpoints, 2,185 repeated metadata, and 1,980 did both. A total of 20,919 A1 agents had blank URIs, and 1,111 had transfers through Seaport. The artifact includes a confirmed sale of an identity with no service configured. Some identities may have been registered for later use or resale.}

\revA{\textbf{A2 hollow agents.} We defined the classification rules and applied them by script. Saved A2 failure reasons determine the basic categories. For cases without valid endpoints, our heuristics check NFT-style metadata, batch naming patterns, then test/noise. The first match sets the category. Test/noise covers test-like names, numeric placeholders, and repeated test descriptions. Other thin metadata covers unmatched cases and metadata the script could not decode. These categories do not change the A2 total (Table~\ref{tab:hollow-breakdown}).}

\begin{table}[t]
\caption{Categories of hollow agents, with per-chain counts.}
\label{tab:hollow-breakdown}
\centering
\setlength{\tabcolsep}{3.6pt}
\begin{tabular}{@{}lrrrr@{}}
\toprule
Category & ETH & Base & BNB & Total \\
\midrule
No URI                   & 17,143 & 18,777 &  6,679 & 42,599 \\
Unreachable URI          &  2,596 &  4,040 &  5,420 & 12,056 \\
Malformed/empty metadata &  2,041 &  2,083 &  1,188 &  5,312 \\
NFT collectible          &      1 &     12 &    314 &    327 \\
Batch-issued             &    759 &    177 & 40,121 & 41,057 \\
Test or noise            &  2,111 &     32 &  5,327 &  7,470 \\
Other thin metadata      &  6,420 & 13,134 &  5,181 & 24,735 \\
Dead endpoints           &     70 &    668 &  1,286 &  2,024 \\
\midrule
Total hollow              & 31,141 & 38,923 & 65,516 &135,580 \\
\bottomrule
\end{tabular}
\end{table}

\revA{Table~\ref{tab:hollow-breakdown} shows different reasons for A2 across the chains:} Ethereum and Base have large missing-URI and thin-metadata segments, whereas BNB Smart Chain is dominated by platform batch issuance. \revA{BNB Smart Chain accounted for 40,121 of the 41,057 batch-issued cases. Batch issuance made up 61.2\% of the hollow agents on that chain.} Most hollow agents \revA{had no usable service in the retained registration records}. Among the 135,580 hollow agents, 135,395 had \revA{no recorded usable service}, while only 185 \revA{had prior registration updates}.

Several observations suggest that many hollow agents were not created to provide services. We found NFT-like registrations with images but no functionality, large batches of platform-issued agents, and registration files describing minting scripts or agent ranges rather than usable endpoints. Combined with the marketplace activity discussed in Section~\ref{sec:discussion}, these patterns suggest that some ERC-8004 identities are created primarily for reservation, visibility, or future trading rather than providing usable services.

The chains show different patterns of hollow agents. Ethereum is dominated by missing URIs and large same-owner clusters, suggesting many placeholder registrations. Base has fewer hollow agents, but more metadata mismatches and shadow endpoints among the agents that remain usable. BNB Smart Chain contains the largest hollow population and is dominated by platform batch issuance.

\revA{\textbf{A3 shared tools.} Among the 3,226 A3 findings, 566 agents advertised different functions but listed the same six cryptocurrency tools. Two examined services returned fixed templates. In these cases, different service descriptions did not lead to different tool catalogs.}

\revA{Of the 100 sampled A3 cases, seven showed a clear mismatch between the advertised service and returned interface. Base agent \#26478 advertised electric-vehicle charging management, but its MCP tools and A2A card described cryptocurrency analysis. Base agent \#35930 advertised research reports and literature reviews. Its returned interface offered agent search and reputation lookup. These cases suggest possible misleading registrations.}

\revA{\textbf{A4 endpoint settings.} The 80 flagged agents had 221 endpoint check records. Removing repeats of the same URL under the same agent leaves 124 records with an A4 issue. \crchange{Fifty agents listed the hostname \texttt{localhost}. One other agent listed \texttt{127.0.0.1}, the numeric loopback IP in Table~\ref{tab:a4-details}. Both point to the caller's machine, so neither reaches the remote provider.} Plaintext HTTP was the most frequent issue, affecting 70 of the 80 agents. The client and server exchange data without TLS encryption over these connections.}

\begin{table}[t]
\caption{\revA{A4 issues in the 80 flagged agents. Endpoint checks include repeated records. A check can have more than one issue.}}
\label{tab:a4-details}
\centering
\footnotesize
\begingroup\rowcolors{1}{revisionblue}{revisionblue}
\begin{tabular}{@{}lrr@{}}
\toprule
Issue & Agents & Endpoint checks \\
\midrule
Plaintext HTTP & 70 & 169 \\
Bare IP & 11 & 31 \\
Dynamic tunnel & 10 & 21 \\
\crchange{Numeric loopback IP} & 1 & 2 \\
Private IP & 1 & 1 \\
\bottomrule
\end{tabular}\endgroup
\end{table}

\revA{\textbf{A5 profile changes.} The 53 flagged agents had a median of ten URI updates and no recorded ownership changes. On BNB Smart Chain, agent \#36035 described registry scanning and agent \#36336 described arbitrage. Both were among six agents under one owner whose final profiles shared a name, an endpoint, and a ``Buy \$BOB'' message. Base agent \#19699 kept its ID as its description changed from analyzing voter sentiment to tracking DeFi fees and liquidations. Base agent \#22739 kept its Chinese translation role when its profile dropped the test label. Routine updates like this can also trigger the text rule.}

\begin{center}
    \begin{myboxc} \textbf{Finding 2:} Among the 135,580 hollow agents, 99.86\% \revA{had no usable service in the retained records}, while only 0.14\% \revA{had prior registration updates}, \revA{consistent with placeholder or unfinished registrations}. \revA{Other \crchange{issues} can mislead clients or expose them to unsafe services.}
    \end{myboxc}
\end{center}

\subsection{Interaction Outcomes}
\label{sec:interaction-outcomes}

\revA{Table~\ref{tab:interaction-coverage} shows how many services reached each step. Unavailable agent cards or tool lists caused most tests to stop before judging. The judge assessed 751 of 1,388 A2A listings (54.1\%) and 854 of 2,047 MCP listings (41.7\%). Listings that stopped before judging are absent from the four-layer results.}

\begin{table}[!htbp]
\caption{\revA{Services listed for testing and interaction records assessed by the judge. An agent listing both protocols is counted in both columns.}}
\label{tab:interaction-coverage}
\centering
\footnotesize
\begingroup\rowcolors{1}{revisionblue}{revisionblue}
\begin{tabular}{@{}lrr@{}}
\toprule
Stage & A2A & MCP \\
\midrule
Agents listing the protocol & 1,388 & 2,047 \\
Agent card unavailable & 637 & -- \\
Tool list unavailable & -- & 1,181 \\
Empty tool list & -- & 11 \\
Client error before judging & -- & 1 \\
Distinct agents assessed & 751 & 854 \\
Repeated interaction records & 6 & 5 \\
Interaction records assessed & 757 & 859 \\
Total interaction records & \multicolumn{2}{r}{\textbf{1,616}} \\
\bottomrule
\end{tabular}\endgroup
\end{table}

\begin{table}[t]
\caption{Runtime interaction layer outcomes on the completed \textit{AgentBob} and \textit{Tool Prober} traces.}
\label{tab:interaction}
\centering
\begin{tabular}{@{}lrrrrr@{}}
\toprule
Protocol & L1 fail & L2 fail & L3 fail & L4 fail & All pass \\
\midrule
A2A (757) & 713 & 3 & 25 & 1 & 15 \\
 & (94.19\%) & (0.40\%) & (3.30\%) & (0.13\%) & (1.98\%) \\
MCP (859) & 5 & 501 & 278 & 1 & 74 \\
 & (0.58\%) & (58.32\%) & (32.36\%) & (0.12\%) & (8.61\%) \\
\midrule
Total (1,616) & 718 & 504 & 303 & 2 & 89 \\
 & (44.43\%) & (31.19\%) & (18.75\%) & (0.12\%) & (5.51\%) \\
\bottomrule
\end{tabular}
\end{table}

\crchange{Table~\ref{tab:interaction} groups the 1,616 traces by the judge's initial verdict, either a pass or the first failed layer.}
\revA{The judge marked 89 of 1,616 traces (5.51\%) as passing all four layers. \crchange{Two experts independently reviewed all 89 passes (Section~\ref{sec:tool-evaluation}) and reclassified 11 MCP traces as L2 failures due to repeated rate limits. This left 78 confirmed passes (4.83\% of all judged traces).} The judge classified 98.02\% of A2A traces and 91.39\% of MCP traces as failures.} L4 failures are rare (2 traces, 0.12\%) because most services break before semantic comparison.

\subsection{Interaction Failure Patterns}
\label{sec:protocol-failures}

\revA{We manually analyzed all 1,616 saved interaction records, grouped failures by the judge's first failed layer, and examined errors and target responses in each group for recurring patterns. Section~\ref{sec:tool-evaluation} separately checks 100 reported failures per protocol and all traces marked as passes. These checks assess the judge's accuracy.}

A2A failures concentrate at L1. Among the 713 A2A traces that fail at L1, most targets expose enough metadata to be discovered, but the declared A2A message channel does not return a usable response. In these cases, AgentBob sends a concrete \texttt{message/send} request, yet the target returns an empty body or no readable JSON-RPC response. This pattern indicates that many A2A declarations stop at the discovery layer: the agent card or endpoint reference exists, but the runtime service behind it is missing, misconfigured, or unable to handle the protocol request. \revA{For example, the client retrieved the card for Base agent \#24290 and sent a message. The endpoint returned HTTP 200 with no message text, so the judge recorded an L1 failure.}

The other A2A failures are much less frequent. Only 3 traces fail at L2, where the endpoint responds but refuses to serve the request, mainly because of input filtering. Another 25 traces fail at L3 because the endpoint responds but does not produce a substantive result. These responses include empty search results, generic acknowledgements, echoed input, fixed credential records, and welcome or out-of-scope messages. Such behavior suggests that the service can receive requests but only returns generic or placeholder responses. Only one A2A trace reaches L4 and then fails because the response does not match the advertised function.

MCP failures concentrate at L2 and L3. The 501 MCP traces that fail at L2 are dominated by upstream rate-limit or quota errors exposed verbatim to callers, especially \texttt{CoinGecko 429} responses on price, market, and DeFi-statistics tools. The 278 MCP traces that fail at L3 show catalog surfaces without computation: byte-identical outputs across distinct inputs, echoed inputs wrapped in boilerplate, initialization metadata returned for every tool call, or placeholder strings such as \texttt{undefined}, \texttt{mock}, and \texttt{TODO}.

A2A and MCP fail in different ways. A2A often breaks before communication, whereas MCP usually accepts requests but fails to perform the advertised function. In both cases, service declarations provide little assurance of actual usability.

\begin{center}
    \begin{myboxc} \textbf{Finding 3:} \revA{The judge marked only 89 of the 1,616 A2A/MCP traces (5.51\%) as passing all four layers.} A2A failures concentrated before communication, whereas MCP failures concentrated before task completion.
    \end{myboxc}
\end{center}

\section{Discussion}
\label{sec:discussion}

Beyond the quantitative results, our measurements reveal broader ecosystem issues, including NFT-style treatment of agent identities, prompt injection risks, and runtime failures. \revA{We also compare our results with reputation and validation records.} This section discusses these findings, explains the A1/A5 thresholds, and outlines threats to validity.

\subsection{ERC-8004 Agents as NFTs}

Because ERC-8004 identities inherit ERC-721 transfer and approval semantics, they can be traded through NFT infrastructure even without exposing a usable service. We focus on \textit{OpenSea}~\cite{openseaSeaport} and identify NFT-style activity using two signals: transfers routed through Seaport contracts as evidence of sales, and \textit{OpenSea} transfer approvals as evidence of listing intent. Agents satisfying either condition are counted.

Table~\ref{tab:nft-play} identifies 5,707 agents that have been sold or listed through NFT marketplaces, accounting for 3.99\% of the dataset. Nearly all of them are on Ethereum, where 5,653 agents show evidence of \textit{OpenSea} sales or listings. We further observe 207 owners associated with 4,702 listed agents, suggesting that some operators manage large portfolios of tradable agent identities. Base and BNB Smart Chain show little marketplace activity by comparison.

\begin{table}[!htbp]
\caption{NFT-style treatment of ERC-8004 agents on \textit{OpenSea}.}
\label{tab:nft-play}
\centering
\footnotesize
\begin{tabular}{@{}lrrrrrr@{}}
\toprule
Chain & Sold & Listed & Both & Appr. & Union & Rate \\
\midrule
Ethereum & 1,205 & 4,702 & 254 & 207 & 5,653 & 17.71\% \\
Base & 0 & 51 & 0 & 20 & 51 & 0.11\% \\
BNB & 0 & 3 & 0 & 3 & 3 & 0.00453\% \\
\midrule
Total & 1,205 & 4,756 & 254 & 230 & 5,707 & 3.99\% \\
\bottomrule
\end{tabular}
\end{table}

NFT activity is strongly associated with abuse. Among the 5,707 agents that were sold or listed on NFT marketplaces, 99.79\% are hollow and 94.60\% belong to same-owner registration clusters. On Ethereum, almost all NFT-traded agents (5,650 of 5,653) cannot provide a usable service, suggesting that many ERC-8004 agents enter NFT markets before they ever become functional services.

These findings suggest that some ERC-8004 identities function more as tradable assets than service endpoints. \revA{Ethereum agent \#13949 described itself as a placeholder with no functionality. It invited purchase inquiries by email. Its owner also granted transfer approval to the OpenSea Conduit for this registry.}\footnote{Agent \#13949: \href{https://opensea.io/item/ethereum/0x8004a169fb4a3325136eb29fa0ceb6d2e539a432/13949}{OpenSea profile} and \href{https://etherscan.io/tx/0x9a0e43eaf7981f9259f6f440b526a6d585e0e96e5db9d1b55fce241d5bbacbe2\#eventlog}{approval transaction}.} \revA{These records support resale as a possible motive.}

\begin{center}
    \begin{myboxc} \textbf{Finding 4:} Some ERC-8004 agents are already treated as NFT assets rather than services. Many are traded or listed on marketplaces despite never exposing a usable service.
    \end{myboxc}
\end{center}

\subsection{Plaintext URI and Injection Risk}

ERC-8004 allows agent metadata to be stored not only on web servers or IPFS, but also directly inside URIs. In our dataset, many registrations contain inline text, JSON documents, or script-like content embedded directly in the agentURI. If future wallets, browsers, or agent clients pass this content directly to an LLM for summarization or task routing, the registration metadata itself may become an indirect prompt injection vector. Prior work has shown that externally retrieved content can manipulate LLM-integrated systems when it is treated as instructions rather than untrusted input~\cite{greshake2023notwhat,liu2023prompt}.

Our dataset already contains examples of such content. BNB Smart Chain agent \#9966 stores trading instructions directly in its description, while Ethereum agent \#28544 places raw Solidity source code in its agentURI. We also observed multiple agents embedding \texttt{ethers.js} scripts containing RPC endpoints, wallet operations, and contract interactions. Although we did not observe successful prompt injection or code execution, these examples show that executable code and instructions can already appear in ERC-8004 metadata.

\begin{center}
    \begin{myboxc} \textbf{Finding 5:} Some ERC-8004 agents already embed instructions, code, and scripts in their metadata, raising indirect prompt injection risks for LLM-integrated clients.
    \end{myboxc}
\end{center}

\subsection{Threshold Calibration for the A1 and A5 Count Gates}
\label{sec:threshold-calibration}

A1 and A5 require thresholds to distinguish unusually large owner clusters from normal usage patterns and unusually frequent URI changes from ordinary updates. We therefore vary the threshold value $N$ and measure how many agents would be flagged under each setting.

\begin{figure}[t]
\centering
\includegraphics[width=0.98\linewidth]{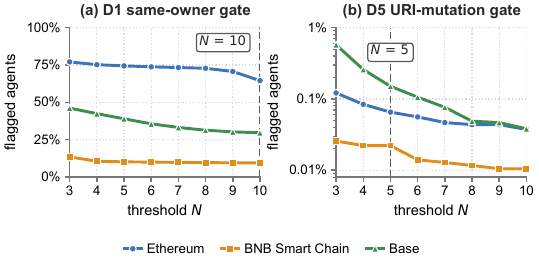}
\caption{Threshold calibration for A1 and A5. The figures show how the fraction of flagged agents changes as the threshold value $N$ increases.}
\label{fig:threshold-sweep}
\end{figure}

Figure~\ref{fig:threshold-sweep} shows the threshold-selection results. For A1, the same-owner curve decreases smoothly and does not exhibit a clear knee, so we adopt a conservative threshold of $N=10$ to avoid labeling small owner groups as Sybil registrations. For A5, the number of flagged agents drops quickly as the URI-update threshold increases from 1 to 5 and changes only slightly afterward, so we select $N=5$.

\subsection{\revA{Comparison with Reputation and Validation Records}}
\label{sec:registry-comparison}

\revA{\textbf{Reputation.} We counted feedback through April 17, 2026 on Ethereum, April 19 on Base, and April 18 on BNB Smart Chain. The 133,493 feedback records covered 33,239 of 143,013 agents (23.24\%), including 4,553 of 7,433 non-hollow agents (61.25\%). Feedback covered 28,686 of 135,580 hollow agents (21.16\%). For 1,827 of these agents, at least one feedback record reported a reachable registration file, and our checks found no valid service endpoint in the same file. For example, Base agent \#19391 had a reachable IPFS registration file with no declared services. We retrieved all pages of query results. Feedback evaluates different aspects of services, and a small number of submitters provided most of it. We found ten owners posting 223 reviews for each other. One owner funded the other nine. Two held 320 and 31 identities and were flagged for A1. The reviews used placeholder links. \textbf{These findings suggest possible reputation manipulation. Feedback does not guarantee a usable service.}}

\revA{\textbf{Validation.} Owners or authorized operators can request a response from a named validator. Registration and reputation feedback do not create validation records automatically. The historical subgraphs returned no validation records. The Agent0 configuration we inspected had paused validation indexing and left the data source empty. We therefore queried the on-chain ValidationRequest and ValidationResponse events from deployment through April 17, 2026 (Ethereum), April 19 (Base), and April 18 (BNB Smart Chain) (Table~\ref{tab:validation-events}). Base had 12 requests and seven responses, all for agent \#25331. Five requests had no response by the cutoff. All responses scored 100 with the tag tee-attestation. Requester and validator were the same address, so the responses are not independent checks. No matching events were found on Ethereum or BNB Smart Chain in the checked block ranges. Limited external validation data prevent a deeper analysis.}

\begin{table}[t]
\caption{\revA{Validation events from deployment through April 17, 2026 (Ethereum), April 19 (Base), and April 18 (BNB).}}
\label{tab:validation-events}
\centering
\footnotesize
\begingroup\rowcolors{1}{revisionblue}{revisionblue}
\begin{tabular}{@{}lrrr@{}}
\toprule
Chain & Checked blocks & Requests & Responses \\
\midrule
Ethereum & 24,339,874--24,898,112 & 0 & 0 \\
Base & 41,663,785--44,905,793 & 12 & 7 \\
BNB & 79,027,277--93,170,017 & 0 & 0 \\
\bottomrule
\end{tabular}\endgroup
\end{table}

\subsection{Threats to Validity}
\label{sec:threats}

\revA{\textbf{Abuse definitions.} A legitimate provider may register several services (A1). Unfinished deployments or temporary outages (A2), incorrect or local test addresses (A4), and maintenance or documented migration (A5) can also trigger the corresponding checks. Other abuse classes may be missing because coverage has not been independently checked. We map classes to client steps and review cases against saved records. We limit labels to service problems and do not infer harmful intent.}

\revA{\textbf{Protocol differences.} Protocol versions may cause failures even when services are available. To reduce this risk, \tool\ uses \texttt{tasks/send} as an A2A fallback. We also retry card retrieval and MCP discovery up to three times.}

\revA{\textbf{Detection errors.} Rule-based checks may be imprecise. Short descriptions, long records, and model choice can affect LLM judgments. We require evidence and retain decision records. Two experts independently reviewed 633 positive and 589 negative cases (Section~\ref{sec:tool-evaluation}). They confirmed 97.95\% of positive and 97.45\% of negative decisions. These results support the reliability of our checks.}

\revA{\textbf{Threshold choices.} Threshold choices affect counts, and normal updates may trigger A5. We test several values (Section~\ref{sec:threshold-calibration}). A1 uses ten registrations to avoid flagging small owner groups. A5 uses five updates, where counts level off. We also require similarity below 0.6 between adjacent versions.}

\revA{\textbf{Repeated findings.} Shared owners or endpoints can produce repeated findings. We group A1 findings by owner and report shared endpoints and repeated metadata. We interpret our counts as registered agents, not independent services.}

\revA{\textbf{Sampling limits.} Unequal selection chances may affect the error margin. The review alone cannot establish recall. We sample different groups, review all A4 and A5 findings, and check negative cases for missed issues. We treat the 10-percentage-point margin as a target.}

\section{Related Work}

\subsection{Smart Contract and Blockchain Defect Detection}

Most blockchain security work studies smart-contract code vulnerabilities. Oyente analyses Ethereum contracts for vulnerability patterns~\cite{luu2016oyente}, ContractFuzzer fuzzes smart contracts to detect security issues~\cite{jiang2018contractfuzzer}, and a broad line of static analysers, symbolic-execution engines, fuzzers, and learning-based detectors extends this coverage~\cite{tsankov2018securify,nikolic2018maian,feist2019slither,mossberg2019manticore,kalra2018zeus,torres2018osiris,nguyen2020sfuzz,tikhomirov2018smartcheck,krupp2018teether,rodler2019sereum,so2020verismart,wang2021contractward}. Surveys and large-scale evaluations organise attacks such as reentrancy, timestamp dependence, and mishandled exceptions~\cite{atzei2017survey,durieux2020empirical}. Direct measurement studies examine Ponzi schemes~\cite{chen2018detecting,bartoletti2020dissecting}, phishing~\cite{wu2022who}, honeypots~\cite{torres2019art}, and token spam or rug-pull behaviour~\cite{cernera2023token}. Broader Ethereum graph analysis and DeFi systematization studies provide ecosystem context rather than direct measurements of every listed fraud class~\cite{chen2018understanding,werner2022sok,zhou2023sok}. This paper studies a different class of abuse. ERC-8004 agent abuse often do not reside in contract bytecode. They arise from the interaction between on-chain identifiers, off-chain metadata, endpoint infrastructure, and agent runtime behaviour.

\subsection{Agent Communication Protocols}

A2A and MCP address interoperability at the communication layer~\cite{a2a2025protocol,mcp2025spec}. A2A focuses on agent-to-agent collaboration, discovery through agent cards, and HTTP(S) JSON-RPC interaction. MCP focuses on connecting AI applications to tools, data, and workflows. These protocols are part of a broader move toward LLM-based agents that plan, call tools, and delegate tasks~\cite{wang2024survey,xi2023rise,yao2023react,schick2023toolformer,park2023generative,qin2024toolllm,patil2024gorilla,qin2025tool}. ERC-8004 complements these protocols by adding on-chain identity and trust signals. Our results show that this layering creates a new testing requirement: registration, discovery, declared card fields, and runtime task behaviour must be validated together.

\subsection{Interface Testing and Functional Suitability}

Before relying on an ERC-8004 agent, a client must verify that it exists, responds to requests, returns meaningful outputs, and performs the advertised task. Similar validation principles appear in interface contract testing~\cite{robinson2006consumer}, the Web Services Interoperability Basic Profile~\cite{oasis2014basic}, and service or REST API testing research that validates interfaces before use~\cite{canfora2009service,bartolini2009wstaxi,atlidakis2019restler,bozkurt2013testing,waseem2021design}. ISO/IEC~25010 similarly evaluates software functionality through multiple dimensions~\cite{iso25010software}. Rather than proposing a generic testing framework, we derive these four checks directly from ERC-8004 agent-card fields such as endpoints, access requirements, tool catalogs, and tool descriptions.

\subsection{Prompt Injection and LLM-integrated Systems}

Prompt injection research shows that LLM-integrated applications can be manipulated by untrusted inputs or externally retrieved content~\cite{greshake2023notwhat,perez2022ignore,liu2023prompt,liu2024formalizing,wei2023jailbroken,zou2023universal,owasp2025llmtop10,zhan2024injecagent,yi2023benchmarking,debenedetti2024agentdojo}. ERC-8004 registration files become such externally retrieved content when consumed by agent clients. Our discussion of plaintext URI injection extends this concern to blockchain-indexed agent metadata. The registry makes such content persistent and easy to retrieve, but clients should treat it as untrusted input rather than executable instructions.

\section{Conclusion}

We introduced a lifecycle model for ERC-8004 agents, covering identity, descriptor, declaration, endpoint, and evolution, and used it to define five classes of agent abuse across the whole lifecycle. We developed an automated audit tool based on this model, with an overall precision of 97.95\%, and applied it to 143,013 agents across \textit{Ethereum}, \textit{Base}, and \textit{BNB Smart Chain}. We found that 94.80\% could not provide a usable service, 98.77\% exhibited at least one form of abuse, and \revA{the judge marked only 5.51\% of A2A/MCP interaction traces as passing all four layers.} We further observed NFT-style treatment of agent identities and metadata that could facilitate indirect prompt injection. Together, these findings suggest that on-chain registration alone provides little assurance about the behavior of an agent in practice.

\microtypesetup{activate=false}
\clearpage
\bibliographystyle{IEEEtran}
\bibliography{references}

@misc{derossi2025erc8004,
  author = {Marco De Rossi and Davide Crapis and Jordan Ellis and Erik Reppel},
  title  = {{ERC-8004: Trustless Agents}},
  year   = {2025},
  howpublished = {Ethereum Improvement Proposals, no. 8004 (Draft)},
  note   = {\url{https://eips.ethereum.org/EIPS/eip-8004}}
}

@misc{entriken2018erc721,
  author = {William Entriken and Dieter Shirley and Jacob Evans and Nastassia Sachs},
  title  = {{ERC-721: Non-Fungible Token Standard}},
  year   = {2018},
  howpublished = {Ethereum Improvement Proposals, no. 721},
  note   = {\url{https://eips.ethereum.org/EIPS/eip-721}}
}

@misc{openseaSeaport,
  author       = {{OpenSea}},
  title        = {{Seaport}},
  year         = {2022},
  howpublished = {OpenSea Developer Documentation},
  note         = {\url{https://docs.opensea.io/docs/seaport}, accessed June 13, 2026}
}

@misc{agent0subgraphs2026,
  author       = {{The Graph Explorer}},
  title        = {{Agent0 ERC-8004 Mainnet Subgraphs: Ethereum, BNB Smart Chain, and Base}},
  year         = {2026},
  howpublished = {The Graph Explorer deployment pages},
  note         = {Ethereum: \url{https://thegraph.com/explorer/subgraphs/FV6RR6y13rsnCxBAicKuQEwDp8ioEGiNaWaZUmvr1F8k}; BNB Smart Chain: \url{https://thegraph.com/explorer/subgraphs/D6aWqowLkWqBgcqmpNKXuNikPkob24ADXCciiP8Hvn1K}; Base: \url{https://thegraph.com/explorer/subgraphs/43s9hQRurMGjuYnC1r2ZwS6xSQktbFyXMPMqGKUFJojb}; accessed June 15, 2026}
}

@misc{8004scan2026,
  title        = {8004scan},
  author       = {{ERC-8004 Ecosystem}},
  year         = {2026},
  howpublished = {\url{https://8004scan.io/}},
  note         = {Accessed: 2026-06-22}
}

@article{vaziry2025towards,
  title={Towards multi-agent economies: Enhancing the a2a protocol with ledger-anchored identities and x402 micropayments for ai agents},
  author={Vaziry, Awid and Garzon, Sandro Rodriguez and K{\"u}pper, Axel},
  journal={arXiv preprint arXiv:2507.19550},
  year={2025}
}

@inproceedings{luu2016oyente,
  author    = {Loi Luu and Duc-Hiep Chu and Hrishi Olickel and Prateek Saxena and Aquinas Hobor},
  title     = {{Making Smart Contracts Smarter}},
  booktitle = {Proc. ACM SIGSAC Conf. Computer and Communications Security (CCS)},
  year      = {2016}
}

@inproceedings{jiang2018contractfuzzer,
  author    = {Bo Jiang and Ye Liu and W. K. Chan},
  title     = {{ContractFuzzer: Fuzzing Smart Contracts for Vulnerability Detection}},
  booktitle = {Proc. 33rd ACM/IEEE Int. Conf. Automated Software Engineering (ASE)},
  year      = {2018}
}

@inproceedings{tsankov2018securify,
  author    = {Petar Tsankov and Andrei Dan and Dana Drachsler-Cohen and Arthur Gervais and Florian B{\"u}nzli and Martin Vechev},
  title     = {{Securify: Practical Security Analysis of Smart Contracts}},
  booktitle = {Proc. ACM SIGSAC Conf. Computer and Communications Security (CCS)},
  year      = {2018}
}

@inproceedings{nikolic2018maian,
  author    = {Ivica Nikoli{\'c} and Aashish Kolluri and Ilya Sergey and Prateek Saxena and Aquinas Hobor},
  title     = {{Finding the Greedy, Prodigal, and Suicidal Contracts at Scale}},
  booktitle = {Proc. 34th Annual Computer Security Applications Conf. (ACSAC)},
  year      = {2018}
}

@inproceedings{feist2019slither,
  author    = {Josselin Feist and Gustavo Grieco and Alex Groce},
  title     = {{Slither: A Static Analysis Framework for Smart Contracts}},
  booktitle = {Proc. 2nd IEEE/ACM Int. Workshop on Emerging Trends in Software Engineering for Blockchain (WETSEB)},
  year      = {2019}
}

@inproceedings{mossberg2019manticore,
  author    = {Mark Mossberg and Felipe Manzano and Eric Hennenfent and Alex Groce and Gustavo Grieco and Josselin Feist and Trent Brunson and Artem Dinaburg},
  title     = {{Manticore: A User-Friendly Symbolic Execution Framework for Binaries and Smart Contracts}},
  booktitle = {Proc. 34th IEEE/ACM Int. Conf. Automated Software Engineering (ASE)},
  year      = {2019}
}

@inproceedings{kalra2018zeus,
  author    = {Sukrit Kalra and Seep Goel and Mohan Dhawan and Subodh Sharma},
  title     = {{ZEUS: Analyzing Safety of Smart Contracts}},
  booktitle = {Proc. 25th Annual Network and Distributed System Security Symp. (NDSS)},
  year      = {2018}
}

@inproceedings{torres2018osiris,
  author    = {Christof Ferreira Torres and Julian Sch{\"u}tte and Radu State},
  title     = {{Osiris: Hunting for Integer Bugs in Ethereum Smart Contracts}},
  booktitle = {Proc. 34th Annual Computer Security Applications Conf. (ACSAC)},
  year      = {2018}
}

@inproceedings{nguyen2020sfuzz,
  author    = {Tai D. Nguyen and Long H. Pham and Jun Sun and Yun Lin and Quang Tran Minh},
  title     = {{sFuzz: An Efficient Adaptive Fuzzer for Solidity Smart Contracts}},
  booktitle = {Proc. 42nd Int. Conf. Software Engineering (ICSE)},
  year      = {2020}
}

@inproceedings{tikhomirov2018smartcheck,
  author    = {Sergei Tikhomirov and Ekaterina Voskresenskaya and Ivan Ivanitskiy and Ramil Takhaviev and Evgeny Marchenko and Yaroslav Alexandrov},
  title     = {{SmartCheck: Static Analysis of Ethereum Smart Contracts}},
  booktitle = {Proc. 1st Int. Workshop on Emerging Trends in Software Engineering for Blockchain (WETSEB)},
  year      = {2018}
}

@inproceedings{krupp2018teether,
  author    = {Johannes Krupp and Christian Rossow},
  title     = {{teEther: Gnawing at Ethereum to Automatically Exploit Smart Contracts}},
  booktitle = {Proc. 27th USENIX Security Symp.},
  year      = {2018}
}

@inproceedings{rodler2019sereum,
  author    = {Michael Rodler and Wenting Li and Ghassan O. Karame and Lucas Davi},
  title     = {{Sereum: Protecting Existing Smart Contracts Against Re-Entrancy Attacks}},
  booktitle = {Proc. 26th Annual Network and Distributed System Security Symp. (NDSS)},
  year      = {2019}
}

@inproceedings{so2020verismart,
  author    = {Sunbeom So and Myungho Lee and Jisu Park and Heejo Lee and Hakjoo Oh},
  title     = {{VeriSmart: A Highly Precise Safety Verifier for Ethereum Smart Contracts}},
  booktitle = {Proc. IEEE Symp. Security and Privacy (S\&P)},
  year      = {2020}
}

@article{wang2021contractward,
  author    = {Wei Wang and Jingjing Song and Guangquan Xu and Yidong Li and Hao Wang and Chunhua Su},
  title     = {{ContractWard: Automated Vulnerability Detection Models for Ethereum Smart Contracts}},
  journal   = {IEEE Transactions on Network Science and Engineering},
  volume    = {8},
  number    = {2},
  pages     = {1133--1144},
  year      = {2021}
}

@inproceedings{atzei2017survey,
  author    = {Nicola Atzei and Massimo Bartoletti and Tiziana Cimoli},
  title     = {{A Survey of Attacks on Ethereum Smart Contracts (SoK)}},
  booktitle = {Proc. 6th Int. Conf. Principles of Security and Trust (POST)},
  year      = {2017}
}

@inproceedings{durieux2020empirical,
  author    = {Thomas Durieux and Jo{\~a}o F. Ferreira and Rui Abreu and Pedro Cruz},
  title     = {{Empirical Review of Automated Analysis Tools on 47,587 Ethereum Smart Contracts}},
  booktitle = {Proc. ACM/IEEE 42nd Int. Conf. Software Engineering (ICSE)},
  year      = {2020}
}

@inproceedings{chen2018detecting,
  author    = {Weili Chen and Zibin Zheng and Jiahui Cui and Edith C. H. Ngai and Peilin Zheng and Yuren Zhou},
  title     = {{Detecting Ponzi Schemes on Ethereum: Towards Healthier Blockchain Technology}},
  booktitle = {Proc. World Wide Web Conf. (WWW)},
  year      = {2018}
}

@article{bartoletti2020dissecting,
  author    = {Massimo Bartoletti and Salvatore Carta and Tiziana Cimoli and Roberto Saia},
  title     = {{Dissecting Ponzi Schemes on Ethereum: Identification, Analysis, and Impact}},
  journal   = {Future Generation Computer Systems},
  volume    = {102},
  pages     = {259--277},
  year      = {2020}
}

@article{wu2022who,
  author    = {Jiajing Wu and Qi Yuan and Dan Lin and Wei You and Weili Chen and Chuan Chen and Zibin Zheng},
  title     = {{Who Are the Phishers? Phishing Scam Detection on Ethereum via Network Embedding}},
  journal   = {IEEE Transactions on Systems, Man, and Cybernetics: Systems},
  volume    = {52},
  number    = {2},
  pages     = {1156--1166},
  year      = {2022}
}

@inproceedings{torres2019art,
  author    = {Christof Ferreira Torres and Mathis Steichen and Radu State},
  title     = {{The Art of The Scam: Demystifying Honeypots in Ethereum Smart Contracts}},
  booktitle = {Proc. 28th USENIX Security Symp.},
  year      = {2019}
}

@inproceedings{cernera2023token,
  author    = {Federico Cernera and Massimo La Morgia and Alessandro Mei and Francesco Sassi},
  title     = {{Token Spammers, Rug Pulls, and Sniper Bots: An Analysis of the Ecosystem of Tokens in Ethereum and in the Binance Smart Chain (BNB)}},
  booktitle = {Proc. 32nd USENIX Security Symp.},
  year      = {2023}
}

@inproceedings{chen2018understanding,
  author    = {Ting Chen and Yuxiao Zhu and Zihao Li and Jiachi Chen and Xiaoqi Li and Xiapu Luo and Xiaodong Lin and Xiaosong Zhang},
  title     = {{Understanding Ethereum via Graph Analysis}},
  booktitle = {Proc. IEEE Conf. Computer Communications (INFOCOM)},
  year      = {2018}
}

@inproceedings{werner2022sok,
  author    = {Sam M. Werner and Daniel Perez and Lewis Gudgeon and Ariah Klages-Mundt and Dominik Harz and William J. Knottenbelt},
  title     = {{SoK: Decentralized Finance (DeFi)}},
  booktitle = {Proc. 4th ACM Conf. Advances in Financial Technologies (AFT)},
  year      = {2022}
}

@inproceedings{zhou2023sok,
  author    = {Liyi Zhou and Xihan Xiong and Jens Ernstberger and Stefanos Chaliasos and Zhipeng Wang and Ye Wang and Kaihua Qin and Roger Wattenhofer and Dawn Song and Arthur Gervais},
  title     = {{SoK: Decentralized Finance (DeFi) Attacks}},
  booktitle = {Proc. IEEE Symp. Security and Privacy (S\&P)},
  year      = {2023}
}

@article{chen2025chatgpt,
  title={When {ChatGPT} Meets Smart Contract Vulnerability Detection: How Far Are We?},
  author={Chen, Chong and Su, Jianzhong and Chen, Jiachi and Wang, Yanlin and Bi, Tingting and Yu, Jianxing and Wang, Yanli and Lin, Xingwei and Chen, Ting and Zheng, Zibin},
  journal={ACM Transactions on Software Engineering and Methodology},
  volume={34},
  number={4},
  articleno={100},
  pages={1--30},
  year={2025},
  publisher={ACM New York, NY},
  doi={10.1145/3702973}
}

@article{chen2026trace,
  title={TRACE: Securing Smart Contract Repository Against Access Control Vulnerability},
  author={Chen, Chong and Bao, Lingfeng and Lo, David and Wang, Yanlin and Shan, Zhenyu and Chen, Ting and Yin, Guangqiang and Yu, Jianxing and Zheng, Zibin and Chen, Jiachi},
  journal={IEEE Transactions on Software Engineering},
  year={2026},
  publisher={IEEE}
}

@article{wang2024survey,
  author    = {Lei Wang and Chen Ma and Xueyang Feng and Zeyu Zhang and Hao Yang and Jingsen Zhang and Zhiyuan Chen and Jiakai Tang and Xu Chen and Yankai Lin and Wayne Xin Zhao and Zhewei Wei and Ji-Rong Wen},
  title     = {{A Survey on Large Language Model based Autonomous Agents}},
  journal   = {Frontiers of Computer Science},
  volume    = {18},
  number    = {6},
  pages     = {186345},
  year      = {2024}
}

@misc{xi2023rise,
  author    = {Zhiheng Xi and Wenxiang Chen and Xin Guo and Wei He and Yiwen Ding and Boyang Hong and Ming Zhang and Junzhe Wang and Senjie Jin and Enyu Zhou and others},
  title     = {{The Rise and Potential of Large Language Model Based Agents: A Survey}},
  year      = {2023},
  howpublished = {arXiv preprint arXiv:2309.07864}
}

@inproceedings{yao2023react,
  author    = {Shunyu Yao and Jeffrey Zhao and Dian Yu and Nan Du and Izhak Shafran and Karthik Narasimhan and Yuan Cao},
  title     = {{ReAct: Synergizing Reasoning and Acting in Language Models}},
  booktitle = {Proc. 11th Int. Conf. Learning Representations (ICLR)},
  year      = {2023}
}

@inproceedings{schick2023toolformer,
  author    = {Timo Schick and Jane Dwivedi-Yu and Roberto Dess{\`i} and Roberta Raileanu and Maria Lomeli and Eric Hambro and Luke Zettlemoyer and Nicola Cancedda and Thomas Scialom},
  title     = {{Toolformer: Language Models Can Teach Themselves to Use Tools}},
  booktitle = {Advances in Neural Information Processing Systems (NeurIPS)},
  year      = {2023}
}

@inproceedings{park2023generative,
  author    = {Joon Sung Park and Joseph C. O'Brien and Carrie J. Cai and Meredith Ringel Morris and Percy Liang and Michael S. Bernstein},
  title     = {{Generative Agents: Interactive Simulacra of Human Behavior}},
  booktitle = {Proc. 36th Annual ACM Symp. User Interface Software and Technology (UIST)},
  year      = {2023}
}

@inproceedings{qin2024toolllm,
  author    = {Yujia Qin and Shihao Liang and Yining Ye and Kunlun Zhu and Lan Yan and Yaxi Lu and Yankai Lin and Xin Cong and Xiangru Tang and Bill Qian and others},
  title     = {{ToolLLM: Facilitating Large Language Models to Master 16000+ Real-world APIs}},
  booktitle = {Proc. 12th Int. Conf. Learning Representations (ICLR)},
  year      = {2024}
}

@inproceedings{patil2024gorilla,
  author    = {Shishir G. Patil and Tianjun Zhang and Xin Wang and Joseph E. Gonzalez},
  title     = {{Gorilla: Large Language Model Connected with Massive APIs}},
  booktitle = {Advances in Neural Information Processing Systems (NeurIPS)},
  year      = {2024}
}

@article{qin2025tool,
  author    = {Yujia Qin and Shengding Hu and Yankai Lin and Weize Chen and Ning Ding and Ganqu Cui and Zheni Zeng and Yufei Huang and Chaojun Xiao and Chi Han and others},
  title     = {{Tool Learning with Foundation Models}},
  journal   = {ACM Computing Surveys},
  volume    = {57},
  number    = {4},
  year      = {2025}
}

@misc{mcp2025spec,
  author = {{Model Context Protocol Contributors}},
  title  = {{Model Context Protocol Specification, 2025-03-26: Tools}},
  year   = {2025},
  howpublished = {\url{https://modelcontextprotocol.io/specification/2025-03-26/server/tools}},
  note   = {accessed June 15, 2026}
}

@misc{a2a2025protocol,
  author = {{Linux Foundation}},
  title  = {{Agent2Agent (A2A) Protocol Specification, Version 0.3.0}},
  year   = {2025},
  howpublished = {\url{https://a2a-protocol.org/v0.3.0/specification/}}
}

@misc{a2a2025legacy,
  author = {{A2A Project}},
  title  = {{Removal of Deprecated A2A Task-Send Endpoints}},
  year   = {2025},
  howpublished = {Official A2A repository commit (May 7)},
  note   = {\url{https://github.com/a2aproject/A2A/commit/41437f722acae0de629bb6ce8db9102e2d98c43d}}
}

@inproceedings{greshake2023notwhat,
  author    = {Kai Greshake and Sahar Abdelnabi and Shailesh Mishra and Christoph Endres and Thorsten Holz and Mario Fritz},
  title     = {{Not What You've Signed Up For: Compromising Real-World LLM-Integrated Applications with Indirect Prompt Injection}},
  booktitle = {Proc. 16th ACM Workshop on Artificial Intelligence and Security (AISec)},
  year      = {2023}
}

@misc{perez2022ignore,
  author    = {F{\'a}bio Perez and Ian Ribeiro},
  title     = {{Ignore Previous Prompt: Attack Techniques For Language Models}},
  year      = {2022},
  howpublished = {NeurIPS ML Safety Workshop; arXiv preprint arXiv:2211.09527}
}

@misc{liu2023prompt,
  author    = {Yi Liu and Gelei Deng and Yuekang Li and Kailong Wang and Tianwei Zhang and Yepang Liu and Haoyu Wang and Yan Zheng and Yang Liu},
  title     = {{Prompt Injection Attack against LLM-Integrated Applications}},
  year      = {2023},
  howpublished = {arXiv preprint arXiv:2306.05499}
}

@inproceedings{liu2024formalizing,
  author    = {Yupei Liu and Yuqi Jia and Runpeng Geng and Jinyuan Jia and Neil Zhenqiang Gong},
  title     = {{Formalizing and Benchmarking Prompt Injection Attacks and Defenses}},
  booktitle = {Proc. 33rd USENIX Security Symp.},
  year      = {2024}
}

@inproceedings{wei2023jailbroken,
  author    = {Alexander Wei and Nika Haghtalab and Jacob Steinhardt},
  title     = {{Jailbroken: How Does LLM Safety Training Fail?}},
  booktitle = {Advances in Neural Information Processing Systems (NeurIPS)},
  year      = {2023}
}

@misc{zou2023universal,
  author    = {Andy Zou and Zifan Wang and Nicholas Carlini and Milad Nasr and J. Zico Kolter and Matt Fredrikson},
  title     = {{Universal and Transferable Adversarial Attacks on Aligned Language Models}},
  year      = {2023},
  howpublished = {arXiv preprint arXiv:2307.15043}
}

@misc{owasp2025llmtop10,
  author = {{OWASP Foundation}},
  title  = {{OWASP Top 10 for Large Language Model Applications}},
  year   = {2025},
  howpublished = {\url{https://owasp.org/www-project-top-10-for-large-language-model-applications/}}
}

@inproceedings{zhan2024injecagent,
  author    = {Qiusi Zhan and Zhixiang Liang and Zifan Ying and Daniel Kang},
  title     = {{InjecAgent: Benchmarking Indirect Prompt Injections in Tool-Integrated Large Language Model Agents}},
  booktitle = {Findings of the Association for Computational Linguistics (ACL)},
  year      = {2024}
}

@misc{yi2023benchmarking,
  author    = {Jingwei Yi and Yueqi Xie and Bin Zhu and Emre Kiciman and Guangzhong Sun and Xing Xie and Fangzhao Wu},
  title     = {{Benchmarking and Defending Against Indirect Prompt Injection Attacks on Large Language Models}},
  year      = {2023},
  howpublished = {arXiv preprint arXiv:2312.14197}
}

@inproceedings{debenedetti2024agentdojo,
  author    = {Edoardo Debenedetti and Jie Zhang and Mislav Balunovi{\'c} and Luca Beurer-Kellner and Marc Fischer and Florian Tram{\`e}r},
  title     = {{AgentDojo: A Dynamic Environment to Evaluate Prompt Injection Attacks and Defenses for LLM Agents}},
  booktitle = {Advances in Neural Information Processing Systems (NeurIPS), Datasets and Benchmarks Track},
  year      = {2024}
}

@inproceedings{douceur2002sybil,
  author    = {John R. Douceur},
  title     = {{The Sybil Attack}},
  booktitle = {Proc. 1st Int. Workshop on Peer-to-Peer Systems (IPTPS)},
  year      = {2002}
}

@inproceedings{ohm2020backstabber,
  author    = {Marc Ohm and Henrik Plate and Arnold Sykosch and Michael Meier},
  title     = {{Backstabber's Knife Collection: A Review of Open Source Software Supply Chain Attacks}},
  booktitle = {Proc. 17th Int. Conf. Detection of Intrusions and Malware, and Vulnerability Assessment (DIMVA)},
  year      = {2020}
}

@inproceedings{duan2021towards,
  author    = {Ruian Duan and Omar Alrawi and Ranjita Pai Kasturi and Ryan Elder and Brendan Saltaformaggio and Wenke Lee},
  title     = {{Towards Measuring Supply Chain Attacks on Package Managers for Interpreted Languages}},
  booktitle = {Proc. 28th Annual Network and Distributed System Security Symp. (NDSS)},
  year      = {2021}
}

@inproceedings{vu2020typosquatting,
  author    = {Duc-Ly Vu and Ivan Pashchenko and Fabio Massacci and Henrik Plate and Antonino Sabetta},
  title     = {{Typosquatting and Combosquatting Attacks on the Python Ecosystem}},
  booktitle = {Proc. IEEE European Symp. Security and Privacy Workshops (EuroS\&PW)},
  year      = {2020}
}

@inproceedings{ladisa2023sok,
  author    = {Piergiorgio Ladisa and Henrik Plate and Matias Martinez and Olivier Barais},
  title     = {{SoK: Taxonomy of Attacks on Open-Source Software Supply Chains}},
  booktitle = {Proc. IEEE Symp. Security and Privacy (S\&P)},
  year      = {2023}
}

@article{qwen3report,
  title   = {Qwen3 Technical Report},
  author  = {Yang, An and Li, Anfeng and Yang, Baosong and others},
  journal = {arXiv preprint arXiv:2505.09388},
  year    = {2025}
}

@misc{thegraphstudio2026,
  title        = {Subgraph Studio},
  author       = {{The Graph Foundation}},
  year         = {2026},
  howpublished = {\url{https://thegraph.com/studio/}},
  note         = {Accessed: 2026-06-28}
}

@inproceedings{vu2021lastpymile,
  author    = {Duc-Ly Vu and Fabio Massacci and Ivan Pashchenko and Henrik Plate and Antonino Sabetta},
  title     = {{LastPyMile: Identifying the Discrepancy between Sources and Packages}},
  booktitle = {Proc. 29th ACM Joint European Software Engineering Conf. and Symp. Foundations of Software Engineering (ESEC/FSE)},
  year      = {2021}
}

@misc{iso25010software,
  author = {{ISO/IEC}},
  title  = {{ISO/IEC 25010:2011 --- Systems and Software Engineering --- SQuaRE --- System and Software Quality Models}},
  year   = {2011},
  howpublished = {International Standard},
  note   = {\url{https://www.iso.org/standard/35733.html}}
}

@misc{oasis2014basic,
  author = {{OASIS}},
  title  = {{Basic Profile Version 1.2}},
  year   = {2014},
  howpublished = {OASIS Committee Specification 01},
  note   = {\url{https://docs.oasis-open.org/ws-brsp/BasicProfile/v1.2/BasicProfile-v1.2.html}}
}

@misc{robinson2006consumer,
  author = {Ian Robinson},
  title  = {{Consumer-Driven Contracts: A Service Evolution Pattern}},
  year   = {2006},
  howpublished = {\url{https://martinfowler.com/articles/consumerDrivenContracts.html}}
}

@incollection{canfora2009service,
  author    = {Gerardo Canfora and Massimiliano Di Penta},
  title     = {{Service-Oriented Architectures Testing: A Survey}},
  booktitle = {Software Engineering, International Summer Schools (ISSSE), Revised Tutorial Lectures},
  series    = {Lecture Notes in Computer Science},
  volume    = {5413},
  publisher = {Springer},
  pages     = {78--105},
  year      = {2009},
  doi       = {10.1007/978-3-540-95888-8_4}
}

@inproceedings{bartolini2009wstaxi,
  author    = {Cesare Bartolini and Antonia Bertolino and Eda Marchetti and Andrea Polini},
  title     = {{WS-TAXI: A WSDL-based Testing Tool for Web Services}},
  booktitle = {Proc. 2nd Int. Conf. Software Testing, Verification, and Validation (ICST)},
  year      = {2009}
}

@inproceedings{atlidakis2019restler,
  author    = {Vaggelis Atlidakis and Patrice Godefroid and Marina Polishchuk},
  title     = {{RESTler: Stateful REST API Fuzzing}},
  booktitle = {Proc. 41st Int. Conf. Software Engineering (ICSE)},
  year      = {2019}
}

@article{bozkurt2013testing,
  author    = {Mustafa Bozkurt and Mark Harman and Youssef Hassoun},
  title     = {{Testing and Verification in Service-Oriented Architecture: A Survey}},
  journal   = {Software Testing, Verification and Reliability},
  volume    = {23},
  number    = {4},
  pages     = {261--313},
  year      = {2013}
}

@article{waseem2021design,
  author    = {Muhammad Waseem and Peng Liang and Mojtaba Shahin and Amleto Di Salle and Gast{\'o}n M{\'a}rquez},
  title     = {{Design, Monitoring, and Testing of Microservices Systems: The Practitioners' Perspective}},
  journal   = {Journal of Systems and Software},
  volume    = {182},
  pages     = {111061},
  year      = {2021}
}

@misc{nistSampleSizes,
  author = {{NIST/SEMATECH}},
  title = {e-Handbook of Statistical Methods: Selecting Sample Sizes},
  howpublished = {\url{https://www.itl.nist.gov/div898/handbook/ppc/section3/ppc333.htm}}
}

\end{document}